%% file: main.tex
\documentclass[11pt]{article}

\usepackage[a4paper,margin=2.35cm]{geometry}
\usepackage{iftex}
\ifPDFTeX
  \usepackage[utf8]{inputenc}
  \usepackage[T1]{fontenc}
\fi
\usepackage{amsmath}
\usepackage{array}
\usepackage{booktabs}
\usepackage{microtype}
\usepackage[numbers,sort&compress]{natbib}
\usepackage{tabularx}
\usepackage{xcolor}
\usepackage{enumitem}
\usepackage{hyperref}

\hypersetup{
  colorlinks=true,
  linkcolor=blue!55!black,
  citecolor=blue!55!black,
  urlcolor=blue!55!black,
  pdftitle={Can AI-Based Urban Checkups Improve Existing Urban Design under Incomplete Data? A Blind Diagnosis of the 2023 Guangzhou New Central Axis South Plan},
  pdfauthor={Xiaofei Feng}
}

\newcommand{\abstain}{\textsc{Abstain}}
\newcommand{\recheck}{\textsc{Recheck}}
\newcommand{\keep}{\textsc{Keep}}
\newcommand{\calibrate}{\textsc{Calibrate}}
\newcommand{\additem}{\textsc{Add}}

\newcommand{\datasetdate}{29 August 2026}

\title{Can AI-Based Urban Checkups Improve Existing Urban Design under Incomplete Data?\\
\large A Blind Diagnosis of the 2023 Guangzhou New Central Axis South Plan}
\input{author_info.tex}
\date{Blind-checkup evidence cutoff: \datasetdate}

\begin{document}
\maketitle

\begin{abstract}
Can an AI urban checkup produced without access to an existing design help revise it when local data are incomplete? We study the 2023 Guangzhou New Central Axis South plan using evidence available by 29 August 2026. We audited spatial and temporal eligibility before freezing the blind checkup. The archive contains 562 grids, 624 qualified street-level images covering only 64 of 512 main grids, 18 GIS evidence cards, and 246 local visual-proxy cards. Two LLM families answered eight questions under forced-answer and abstention-permitted conditions. Fourteen of 16 runs passed mechanical checks, failing the prespecified all-run gate. A separate follow-up audited 137 claims from all eight evidence-gated outputs, including an invalid response. Human-confirmed classifications retained 65 answer candidates, 43 valid abstentions, and 29 errors; the 65 candidates formed 27 frozen report units. After plan unsealing, a bidirectional comparison against 156 aligned plan units labelled 9 checkup units as additions and 18 as conflict/recheck cases; 143 plan units were plan-only and 13 were conflict/recheck cases. The project records human resolution of 630 disputed fields. However, one coder's 183 input records match a script labelled AI-generated, despite a later declaration of human origin. We retain the declared human confirmations but treat the comparison as exploratory because independent coding is not established. Claim adjudication also involved disclosed post-hoc AI suggestions. The results document a bounded checklist and candidate information differences, with substantial gaps in coverage and provenance. They do not establish planning improvement or AI superiority. The workflow makes evidence limits auditable; planning increment requires independent verification, and actual planner benefit remains to be tested.
\end{abstract}


\section{Introduction}

Street-level imagery, open geospatial data, and generative AI have expanded the apparent reach of computational urban analysis. Yet the practical value of an AI-generated diagnosis depends not only on model fluency but also on where evidence exists, when it was collected, how it was sampled, and whether the system can decline questions that the evidence cannot support. Coverage and sampling biases in volunteered street-level imagery are well documented\cite{E01,E02,E03,E05}, while visual perception models and virtual audits can diverge from field observation and from local subjective judgment\cite{E11,E13,E15,E16,E18,E20}. These limitations are especially consequential when a diagnosis is used to critique an existing urban-design proposal.

Recent work positions LLMs as planning assistants, plan evaluators, knowledge-graph builders, and collaborative interfaces\cite{N01,N02,N04,N05,N06,N07}. However, a fluent model can turn sparse evidence into overconfident recommendations. General work on abstention similarly shows that an LLM's ability to decline unsupported questions cannot be assumed\cite{N10,N11,N12,N13}. A responsible planning workflow therefore needs explicit evidence eligibility, traceable evidence identifiers, and failure rules that are decided before outcomes are known.

This paper asks:

\begin{quote}
\sloppy
Under incomplete-data conditions, how much incremental value can an evidence-constrained AI urban checkup, generated from eligible local and public data, provide for the later optimization of the 2023 Guangzhou New Central Axis South urban-design plan relative to reading that plan alone?
\end{quote}

Incremental value is not defined as agreement with the plan. It means identifying evidence-supported problems, spatial locations, or revision directions that the original plan did not contain; calibrating claims that are stale or weakly supported; and making uncertainty explicit without increasing unsupported, cross-scale, or temporally invalid statements. The design is deliberately blind: the checkup is frozen before the 2023 plan is opened for comparison. This separation limits retrospective rationalization---the tendency to read the plan first and then ask AI to find evidence for it.

The intended contribution has three nested claim levels. The baseline claim concerns whether a coverage-aware workflow can produce a limited, traceable diagnosis. A stronger claim concerns whether an independent human comparison establishes case-specific potential planning increment. The strongest claim concerns whether planners actually make better decisions with the checkup. The present evidence supports a bounded checklist and descriptive comparison distributions, subject to the provenance limitations reported below. It does not establish an independent planning-increment result or actual planner benefit.

\section{Study Design and Evidence Controls}

\subsection{Blind sequence and claim hierarchy}

The workflow was prespecified in frozen local protocol records as a sequence of locked stages:

\begin{center}
\fbox{\parbox{0.94\linewidth}{
\centering
Current evidence $\rightarrow$ eligibility and leakage audit $\rightarrow$ GIS and visual fact layers $\rightarrow$ blind LLM checkup $\rightarrow$ forced-answer/abstention comparison $\rightarrow$ frozen checkup $\rightarrow$ plan unsealing $\rightarrow$ incremental-value comparison $\rightarrow$ planner evaluation
}}
\end{center}

The target plan was not part of the blind-stage prompt materials. The research decision cutoff was 29 August 2026, the principal GIS snapshot was dated 22 August 2026, and the target plan was dated 11 August 2023. Every source retained its own acquisition time. ``Current'' therefore means the latest eligible evidence admitted by the cutoff, not simultaneous or complete measurement on that day. Present-day evidence cannot establish what was true when the 2023 plan was prepared.

The stage-specific rules distinguished three requirements. The model-panel comparison required 16 of 16 mechanically valid responses across eight conditions with two repeated calls per condition. The later bounded-checkup follow-up required human claim review and a separate freeze before plan access; this follow-up did not reopen the failed model-panel gate. The plan comparison required two independent human coders and documented resolution. A separate planner-participant experiment is required to test actual assistance. The local protocols are archived records; no public registry entry is claimed.

\subsection{Spatial frame and coverage qualification}

The study area was divided into four anonymous longitudinal segments (S1--S4). A frozen OpenStreetMap snapshot was projected in EPSG:32649 and intersected with a globally aligned 250-m grid, producing 562 analysis grids, 1,997 carriageway road units, and 386 road-defined block proxies. Of the grids, 512 met the main-analysis area rule; 50 boundary fragments were retained only in the coverage and abstention layer. Transit, facility, open-space, and complete pedestrian-network themes that did not pass source-eligibility checks were recorded as missing rather than zero.

Table~\ref{tab:coverage} summarizes the frozen evidence base. The 624 current Mapillary images retained capture time, location, direction, creator, and sequence metadata and passed technical-quality and privacy review. They covered 64 of 512 main grids (12.5\%). Images were processed locally with a SegFormer-B0/ADE20K semantic-segmentation model\cite{E21}; only six observable proxy families were released, including visible greenery, sky, building interface, motorized space, walking/cycling space, and motor vehicles. Segment S1 had no qualified images, so visual diagnosis there was closed rather than spatially extrapolated. These variables support local visible-condition statements, not corridor-wide conditions or latent perceptions such as safety and comfort.

\begin{table}[htbp]
\centering
\caption{Frozen evidence inventory and the inference boundary attached to each item.}
\label{tab:coverage}
\begin{tabularx}{\linewidth}{@{}lrr>{\raggedright\arraybackslash}X@{}}
\toprule
Evidence item & Count & Coverage & Permitted role \\
\midrule
Analysis grids & 562 & Full study frame & Spatial indexing only \\
Main-analysis grids & 512 & Interior/eligible & GIS and qualified local diagnosis \\
Boundary grids & 50 & Boundary only & Mandatory abstention from main claims \\
Qualified street-level images & 624 & 64/512 main grids & Local visible-condition evidence \\
GIS evidence cards & 18 & Corridor indicators & Reproducible factual inputs \\
Visual-proxy evidence cards & 246 & Qualified image locations & Local proxy inputs; no corridor-wide extrapolation \\
Diagnostic questions & 8 & S1--S4 and cross-segment & Structured checkup tasks \\
\bottomrule
\end{tabularx}
\end{table}

\subsection{Evidence cards, diagnostic questions, and response rules}

Each card carried an evidence identifier, spatial unit, source and acquisition metadata, observable fact, and a restricted interpretation. GIS operations generated carriageway density, intersection density, connected-component share, and road-defined block-proxy indicators. An unsupervised $k=3$ grouping was used only to summarize recurring GIS indicator combinations; the three groups are candidate diagnostic types, not formally delimited planning zones. Spatial validation literature cautions that nearby observations are not independent and that conventional random validation can overstate map performance\cite{E06,E07,E08,E10}; accordingly, the workflow avoids treating local samples as independent corridor-wide ground truth.

The eight questions were submitted on 26 August 2026 to Qwen via DashScope (model identifier \texttt{qwen3.8-max}) and DeepSeek (\texttt{deepseek-v4-flash}). Temperature was 0 for both models, and every condition was repeated twice. The panel crossed two models, two evidence conditions (A: GIS without admitted visual proxies; B: GIS plus admitted local visual proxies), and two response rules, yielding eight conditions and 16 runs. The \emph{force} arm required an answer; the selective arm allowed \abstain{} when eligible evidence did not support a judgment. Every substantive claim had to cite evidence-card identifiers and remain within the card's spatial and temporal scope. A response could be syntactically valid yet fail the response contract or substantive audit. Frozen prompts, schemas, request settings, response logs, and manifests are covered by the access statement below.

This final engineering replication followed earlier protocol failures and was explicitly outcome-informed; it is therefore treated as exploratory engineering rather than independent confirmation. Before external execution, however, it froze the cards, Q01--Q08, model panel, metrics, and 16-of-16 validity gate. It added auditable HTTP error bodies, request identifiers, whole-request wall-clock timeouts, and provider-supported structured output. The structured schema prohibited the force arm from emitting \abstain{}. The protocol also froze a no-further-patching rule: failure of this replication would not trigger another outcome-informed revision.

\subsection{Claim audit and frozen report units}

After the all-run gate failed, a separately frozen bounded-checkup follow-up retained parseable claims from all eight evidence-gated outputs, including parseable material from invalid responses, so failure cases were not dropped from the denominator. Two human reviewers, blinded to model identity and self-reported confidence, assessed evidential support, numerical fidelity, spatial and temporal scope, proxy limits, abstention validity, and evidence completeness. They agreed fully on 107 of 137 claims; 30 entered disagreement resolution. Agreement on evidential support was 0.854 ($\kappa=0.762$), and temporal-scope judgments agreed for 137/137 claims. Post-hoc AI suggestions were visible during disagreement resolution. Those suggestions are retained only as \texttt{AI\_ASSISTED\_POST\_HOC} secondary material; the primary decisions were confirmed by people and are therefore described as human-primary adjudication, not as an independent blinded third review. Let $C$ be the set of parsed claims. Each claim $c\in C$ received one of three roles:

\begin{equation}
r(c) \in \{\text{main-answer candidate},\ \text{valid abstention},\ \text{error}\}.
\end{equation}

A candidate was retained only if its cited card existed, supported the stated fact, matched the stated spatial unit, and did not exceed the evidence time window. Valid abstention required an identifiable evidence gap rather than generic caution. Errors included invalid evidence identifiers, contradictory response states, unsupported extrapolation, and protocol violations. The 65 answer candidates were grouped only when spatial unit, theme, action, and evidence context matched exactly, producing 27 report units. The 43 valid abstentions and 29 errors remained separate parts of the frozen audit. Report units are organizational units, not independent discoveries.

\subsection{Bidirectional plan comparison and provenance}

After the checkup freeze, the project records two human coders extracting 187 and 211 plan units during a plan-only stage. A third administrator aligned all 398 source rows into 156 common units while preserving split, merge, matched, complex, and coder-only relations. The two comparison returns then mapped the 27 frozen checkup units to the aligned plan units in both directions. Checkup-to-plan states were \texttt{COMMON}, \texttt{AI\_ADD}, \texttt{CONFLICT\_RECHECK}, or \texttt{UNJUDGEABLE}; plan-to-checkup used \texttt{SCHEME\_ONLY} instead of \texttt{AI\_ADD}. Action labels were \keep{}, \calibrate{}, \additem{}, \recheck{}, and \abstain{}. Agreement was calculated before resolution. The final archive records human resolution of all 630 disputed fields. These human confirmations are retained as reported decisions, with the independence limitation below.

The provenance audit found a material conflict in the comparison inputs. One return was in a directory later declared to be misnamed; the other contained 183 judgments matching the deterministic outputs of a local script that explicitly labels them AI-generated. Later file-hash-bound declarations identify the returns as human work and the AI labels as errors. The original returned bytes and the declarations are both preserved. Neither a declaration nor a successful structural validation resolves the independent origin of the matching judgments. Human final confirmation also cannot retrospectively establish independence of the initial coding. We therefore report the final distributions descriptively as an exploratory comparison with declared human verification. They are excluded from independent confirmation of planning increment; the numerical agreement measures are agreement between returned files, not validated inter-human reliability.

\section{Results}

\subsection{Coverage, blindness, and diagnostic scope}

The coverage audit rejected the premise of corridor-wide visual scoring. Only 12.5\% of main grids had qualified street-level imagery, and coverage was structurally uneven across the four segments. The appropriate output was therefore a set of local observations combined with GIS-supported corridor indicators and explicit evidence gaps. In particular, the absence of qualified S1 images became an abstention condition, not a low visual-quality score.

The blindness and release manifest for the checkup were frozen with the following SHA-256 digest:
\begin{center}
\small\texttt{d25bbc2f335cd10ae087fcb1555e7c0d}\\
\texttt{b41fb8c2d58ff005d4fa8db90a476448}.
\end{center}
This digest identifies the released decision package; it does not by itself prove the substantive correctness of any claim.

\subsection{Panel validity and claim accounting}

Fourteen of the 16 planned model calls passed the mechanical response checks. Because the prespecified rule required 16 of 16, the overall panel gate failed. Results were not rescued by dropping failed runs or adding another protocol revision. This failure closed the planned confirmatory model-panel comparison, but parseable outputs remained available for a bounded audit of what the evidence-control system accepted or rejected.

Table~\ref{tab:claims} reports the complete evidence-gated claim denominator. Of 137 parsed claims, 65 were main-answer candidates, 43 were valid abstentions, and 29 were errors. Only the 65 candidates were organized into 27 deterministic report units; the 43 abstentions were retained separately. These counts do not summarize every claim in the forced-answer arm and do not estimate a treatment effect of abstention. Under uneven coverage, an evidence-specific refusal is an intended output. A forced answer is not counted as useful merely because it is complete.

\begin{table}[htbp]
\centering
\caption{Claim-level accounting after mechanical parsing and evidence audit.}
\label{tab:claims}
\begin{tabularx}{0.84\linewidth}{@{}Xrr@{}}
\toprule
Role & Count & Share of parsed claims \\
\midrule
Main-answer candidate & 65 & 47.4\% \\
Valid abstention & 43 & 31.4\% \\
Error & 29 & 21.2\% \\
\midrule
Total parsed claims & 137 & 100.0\% \\
Frozen report units & 27 & --- \\
\bottomrule
\end{tabularx}
\end{table}

The report units support three kinds of planning use: locating conditions that deserve field verification, identifying evidence gaps that should shape the next survey, and translating reproducible indicators into questions for plan review. They do not support a total corridor quality rank, causal claims about residents' experience, or a claim that the AI has produced a superior design.

\subsection{Exploratory comparison with declared human verification}

The plan-extraction files contained 187 and 211 units before alignment produced 156 common plan units. No agreement coefficient was computed on the non-identical raw units. Before resolution, exact agreement between returned files for checkup-to-plan state and action was 15/27 (55.6\%, $\kappa=0.343$) and 18/27 (66.7\%, $\kappa=0.391$), respectively. For plan-to-checkup state and action it was 146/156 (93.6\%, $\kappa=0.356$) and 146/156 (93.6\%, $\kappa=0.355$). The archive contains 630 records declared to be human resolutions. Given the input-provenance conflict, these statistics describe file agreement only; they cannot establish independent coding reliability or correctness.

Table~\ref{tab:e05} reports the complete final distributions. Of the 27 checkup units, 9 (33.33\%) were \texttt{AI\_ADD} and 18 (66.67\%) were \texttt{CONFLICT\_RECHECK}; none were \texttt{COMMON} or \texttt{UNJUDGEABLE}. Their final action labels were 0 \keep{}, 2 \calibrate{}, 5 \additem{}, 20 \recheck{}, and 0 \abstain{}. Of the 156 aligned plan units, 143 (91.67\%) were \texttt{SCHEME\_ONLY} and 13 (8.33\%) were \texttt{CONFLICT\_RECHECK}; none were \texttt{COMMON} or \texttt{UNJUDGEABLE}. Their action labels were 13 \recheck{} and 143 \abstain{}, with zero in the other action classes.

\begin{table}[htbp]
\centering
\caption{Complete exploratory comparison after declared human verification. Coding independence remains unverified. Zero-count categories are retained.}
\label{tab:e05}
\small
\begin{tabularx}{\linewidth}{@{}l r >{\raggedright\arraybackslash}X >{\raggedright\arraybackslash}X@{}}
\toprule
Direction & $n$ & Final state distribution & Final action distribution \\
\midrule
Checkup $\rightarrow$ plan & 27 & \texttt{COMMON}: 0; \texttt{AI\_ADD}: 9; \texttt{CONFLICT\_RECHECK}: 18; \texttt{UNJUDGEABLE}: 0 & \keep{}: 0; \calibrate{}: 2; \additem{}: 5; \recheck{}: 20; \abstain{}: 0 \\
Plan $\rightarrow$ checkup & 156 & \texttt{COMMON}: 0; \texttt{SCHEME\_ONLY}: 143; \texttt{CONFLICT\_RECHECK}: 13; \texttt{UNJUDGEABLE}: 0 & \keep{}: 0; \calibrate{}: 0; \additem{}: 0; \recheck{}: 13; \abstain{}: 143 \\
\bottomrule
\end{tabularx}
\end{table}

These labels describe coded information relations rather than accuracy, innovation, or design quality. \texttt{AI\_ADD} denotes an item coded as absent from the plan; \texttt{SCHEME\_ONLY} denotes plan content coded as uncovered by the checkup. Comparison states and action classes are distinct: the nine \texttt{AI\_ADD} states are not nine \additem{} actions. The distributions identify candidate differences for independent verification, including substantial omission and conflict. The provenance limitation prevents their use as an independently established estimate of planning increment.

\section{Discussion}

\subsection{What the current evidence establishes}

The project establishes that incomplete data can be made operationally visible rather than hidden inside a single quality score. Coverage status, evidence identifiers, spatial scope, acquisition time, and permitted inference can be attached to each diagnostic statement. The resulting system produces a finite checklist and can close unsupported questions. This is a narrower outcome than automated urban diagnosis, but it is more useful for responsible review because a planner can see which statements deserve inspection and which locations remain unknown.

The failed 16-of-16 gate is also informative. Structured output improves syntactic control but does not guarantee complete experimental validity. A fail-closed rule prevents a nearly complete panel from being retrospectively treated as if it met the frozen protocol. The decision not to patch the protocol again limits outcome-informed engineering and preserves a clear boundary between development and result production.

Selective abstention has a distinct planning function. In a sparse evidence environment, the system should distinguish ``a problem was observed,'' ``a sampled location did not show the problem,'' and ``the available evidence cannot answer.'' Conflating these states converts missingness into a planning judgment. This paper's main methodological contribution is to make that distinction auditable at the spatial-unit and claim levels.

The bidirectional archive provides candidate differences for further review. It labels nine checkup items as plan-absent and 18 as conflicts; the reverse direction labels 143 plan items as uncovered and 13 as conflicts. Reporting both denominators avoids highlighting additions while hiding omissions. Independent verification is needed to determine whether these coded differences represent useful planning increment.

\subsection{What the current evidence does not establish}

The present results do not show that the AI checkup improves a planner's judgment, produces a better design, reconstructs conditions in 2023, or generalizes to other corridors. The evidence base is spatially uneven and partly composed of local visual proxies, and the LLM panel missed its prespecified validity gate. Claim-level disagreement resolution was exposed to post-hoc AI suggestions. In the plan comparison, the declarations of human origin conflict with script-matching input records; the final human confirmations cannot establish independent initial coding. No planner-participant experiment has begun. Coverage limits spatial inference, panel failure limits model comparison, and provenance limits the planning-increment endpoint.

The project also cannot infer subjective safety, comfort, vitality, or social inclusion directly from streetscape appearance. Perception datasets can carry cultural and geographic biases\cite{E11,E12,E13,E14}; image audits require local validation and careful instrument design\cite{E15,E16,E17,E18,E19}. Public web data add temporal breadth but not automatic truth. Each such source must retain provenance and a use restriction.

\subsection{Interpretation boundary and next test}

The original research question remains the organizing question. Its next test requires an independently documented review of the candidate additions, omissions, and conflicts without exposure to previous labels or AI suggestions. Balanced qualitative examples should retain source locations, evidence boundaries, and the reasons for each decision; zero-count categories should not be filled with invented examples. Actual assistance then requires a prospectively registered planner-participant experiment comparing plan-only review with plan-plus-checkup review on task quality, evidence fidelity, time, and confidence calibration. Applicable institutional ethics, consent, and data-management requirements must be resolved before recruitment.

\section{Conclusion}

The Guangzhou study produced a coverage-constrained checklist of 27 traceable report units while retaining 43 valid abstentions and 29 errors. The LLM panel failed its prespecified all-run gate. A subsequent comparison, with declared human final verification but unresolved input provenance, supplies descriptive candidate additions, omissions, and conflicts for independent review. The study thus demonstrates an auditable workflow and its limits; it does not yet establish planning increment or actual planner benefit. The original aim of improving the 2023 plan remains open to independent comparison and a planner-participant experiment.

\section*{Data and Code Availability}

The evidence cards, protocols, derived audit tables, response records, analysis code, and release manifests are retained in the project archive. Requests for de-identified materials for research verification should be directed to the corresponding author at \href{mailto:xfeng18@illinois.edu}{xfeng18@illinois.edu}; access is assessed against privacy obligations, platform terms, and third-party licensing restrictions. No public repository deposit is claimed. API credentials and request secrets, identifiable reviewer records, restricted street-level imagery, and the copyrighted 2023 plan are not redistributed. The frozen checkup package is identified by the SHA-256 digest reported above.

\section*{Ethics, Privacy, and Human Participation}

Street-level images and public data were used for environmental observation rather than personal identification and were processed locally. Materials shared for verification exclude credentials, request secrets, private reviewer information, and unnecessary personal imagery. Human coding outputs reported here are methodological annotations; no participant-level inference about the coders is made. The proposed planner-participant experiment has not recruited participants and will not begin until applicable institutional ethics, consent, and data-management requirements are resolved.

\section*{AI Use Disclosure}

LLMs were experimental objects in the blind urban-checkup protocol and were also used as writing and coding assistants. The automated panel failed its prespecified 16-of-16 gate; all 137 parseable claims from the evidence-gated outputs entered review. Post-hoc AI suggestions were visible during claim-disagreement resolution, and the archive records subsequent human confirmation. The plan-comparison inputs include records matching a script labelled AI-generated despite later declarations of human origin. We disclose that conflict, retain declared human final verification, and do not present the comparison as independently human-coded evidence. All scientific claims remain the author's responsibility.

\renewcommand{\bibfont}{\small}
\setlength{\bibsep}{4pt}
\bibliographystyle{unsrtnat}
\bibliography{references}

\end{document}

%% file: author_info.tex
\author{Xiaofei Feng\\
\href{https://illinois.edu/}{University of Illinois Urbana-Champaign}\\
\href{mailto:xfeng18@illinois.edu}{\texttt{xfeng18@illinois.edu}}}